\pdfoutput=1
\documentclass[11pt,a4paper]{article}
\usepackage[utf8]{inputenc}
\usepackage[T1]{fontenc}
\usepackage[english]{babel}
\usepackage{amsmath,amssymb,amsthm}
\usepackage{newtxtext,newtxmath}
\usepackage[margin=2.5cm]{geometry}
\usepackage{array,booktabs,graphicx,microtype,authblk,enumitem,setspace,xcolor}
\usepackage[natbibapa]{apacite}
\makeatletter\AtBeginDocument{\NAT@longnamesfalse}\makeatother 
\usepackage[hidelinks]{hyperref}
\addto\extrasenglish{%
  \def\equationautorefname~#1\null{Equation~(#1)\null}%
  }

\renewcommand{\doiprefix}{https://doi.org/\kern-1pt}
\newcommand{\pf}[1]{b_{#1}}
\title{Which weakness keeps a country in its class?\\ Non-compensatory sorting of the 2026 Environmental Performance Index}
\author{Helder Gomes Costa\thanks{Corresponding author: heldergc@id.uff.br}\ }
\author{Leonardo Fernandes Costa}
\affil{Universidade Federal Fluminense, Rua Passos da P\'atria, 156, Niter\'oi, 24220-045, RJ, Brazil}
\date{}
\begin{document}
\maketitle

\begin{abstract}
\noindent Composite indices rank countries by a weighted average, so a severe weakness can be hidden by good results elsewhere. We ask a practical question: which weakness, if any, keeps each country out of the next performance class, and how much would the country have to improve on it? We sort the 177 countries of the 2026 Environmental Performance Index with ELECTRE TRI on twelve criteria. No decision maker sets the class boundaries, so they are taken from quantiles of the data, and the thresholds from the widths of the classes. For 46 countries a single criterion is the only obstacle to the next class. None of the 17 countries with the highest composite scores reaches the best class. Each has at least one blocking criterion, and in eleven a single criterion is the only obstacle. The improvement needed is stated in points of the index, with a median of 3.3; when it is made, all 46 countries move up. If the boundaries are computed again, at most 1.3 points more are needed. To test the stability of these findings, we sort the countries again with 230 combinations of cutting level and thresholds. On average, the criterion named remains an obstacle in 92\% of them, but it is the only obstacle in 48\%. The veto threshold matters most. The diagnosis also depends on the rule used to take the boundaries from the data. The lowest relative position of a country names the same criterion in all 46 cases, but it does not say whether the weakness blocks the class or how much improvement is enough. The analysis gives planners a short list of weaknesses to discuss, and shows how firmly each one holds when the choices of the model change.

\end{abstract}

\section{Introduction}\label{sec:intro}
Governments and international bodies compare countries with composite indices. The indicators are combined by a weighted average, and the score is used to rank the countries or is cut into bands \citep{oecd2008handbook,greco2019composite}. The average is easy to communicate, but it is compensatory: a very poor result on one dimension can be offset by good results on others. In environmental assessment this is a serious objection, because the loss of one kind of natural capital is not made good by gains in another \citep{munda2008social,munda2009noncompensatory}.

An average also gives little help with the next step. A country that wants to improve needs to know what is holding it back. The score says where the country stands, but not whether its position comes from many moderate shortfalls or from one critical weakness.

Multicriteria sorting can answer this question. ELECTRE TRI assigns each alternative to one of several ordered classes by comparing it with the boundaries of the classes, criterion by criterion \citep{yu1992electretri,mousseau1999electretri}. A large deficit on one criterion can block a class, however good the other results are. When this happens, the criterion responsible can be named, and the improvement that the alternative needs on it can be calculated.

Two difficulties arise in public use. First, someone must set the class boundaries. In international comparisons there is often neither a decision maker accepted by all the countries nor a set of countries already classified from which the boundaries could be inferred. We therefore take them from the data. Second, a named weakness is useful only if it does not come from an arbitrary choice of the analyst. The question of this paper is:

\begin{quote}
\emph{Which weakness keeps each country out of the next environmental performance class, how much must the country improve on that criterion to leave the class, and how far does the answer depend on the choices made in the model?}
\end{quote}

We study it with the 2026 Environmental Performance Index (EPI), which covers 177 countries \citep{wendling2026epi}. The paper makes three contributions:
\begin{enumerate}[nosep]
\item a diagnostic for ELECTRE TRI that finds the criterion that alone keeps an alternative out of the next class and gives, in a closed form, the improvement that the alternative needs on it; we call it the \emph{binding-criterion diagnostic} (\autoref{sec:diagnostic});
\item its application to 177 countries (\autoref{sec:results}), with a test of how stable the results are when the parameters and the weights of the model change (\autoref{sec:stability});
\item a comparison of the results with those of other rules for the boundaries, of the composite score and of simpler calculations (\autoref{sec:comparison}).
\end{enumerate}

We do not claim that boundaries based on quantiles are new; \autoref{sec:related} lists earlier uses. They are a means to apply the method when nobody can set the boundaries, and we test what happens when another rule replaces them.

\section{Related work}\label{sec:related}
Three groups of studies are close to this paper: those that assess countries without full compensation between criteria, those that take the class boundaries from the data, and those that ask how an alternative can reach a better position. We review them in this order and end with what is different here.

\paragraph{Non-compensatory assessment of countries} \citet{munda2009noncompensatory} proposed a non-compensatory aggregation for ranking countries, and \citet{greco2019composite} review the treatment of weights, aggregation and robustness in composite indices. Outranking methods have long been used in environmental assessment \citep{geldermann2000fuzzy,cinelli2014sustainability}, and the degree of compensation that they still allow has been studied for PROMETHEE \citep{schar2025compensatory}. For country classification, \citet{Monteiro2018} sorted countries by the components of the Human Development Index with ELECTRE TRI. All these approaches produce either a ranking or a classification. Here we ask what explains the class of each country.

\paragraph{Boundaries taken from the data} ELECTRE TRI was proposed to support decision makers, so the boundaries are usually stated by the decision maker or inferred from alternatives that the decision maker has already assigned to classes \citep{Mousseau1998,dias2002aggregation}. Other studies take the boundaries from the data. This is useful when the aim is to assign alternatives to classes, and not to represent the preferences of a particular decision maker. \citet{gomes2008potencial} used the distribution of the alternatives with two shapes, a pyramid and a diamond. \citet{bisdorff2015quantiles,Bisdorff2022} sorts by outranking with quantiles as class limits. \citet{Angilella2015} used the quartiles of the sector for financial criteria, \citet{Osorio2026} used percentiles to assess education in European regions, and \citet{Fattoruso2025} used quantiles with AHPSort~II. \citet{Fernandez2026} work with one reference action per class and note that asking for these actions can be difficult when the decision maker has only a vague idea of the classes. The present paper applies one rule, compares it with four others (\autoref{sec:rules}), and its question is about the countries.

\paragraph{How to reach a better position} The question of how much an alternative must improve is not new. \citet{Wolters1995} calculated, with PROMETHEE, how much an alternative had to improve its performance on one criterion, the investment cost, to be ranked first. \citet{Kadzinski2016} proposed a way to find the improvement needed to reach a target rank or class, or the deterioration that can be accepted, for all or some of the value functions compatible with the preferences given. They named it \emph{post factum} analysis and applied it to the environmental performance of 30 European cities, sorted into four classes. Two other studies look for the least costly set of actions that leads to a desired classification \citep{Mousseau2018}, or for the balance between cost and classification that the decision maker prefers \citep{Ozpeynirci2021}. This is known as the \emph{inverse sorting problem}. Both studies work with MR-Sort, a simplified version of ELECTRE TRI; the formulation in the second has no veto.

These studies start from a target and look for the change that reaches it. We start from the class and ask what keeps the alternative there. In ELECTRE TRI with a veto, the credibility index separates two causes, a lack of weight in favour and a criterion that blocks. When a single criterion blocks, the improvement that the alternative needs on it follows from the index itself, without optimisation, and can be checked by hand.

\section{Method}\label{sec:method}
The method has two parts. The first sorts the countries into classes: \autoref{sec:electre} summarises ELECTRE TRI and \autoref{sec:profiles} explains how the boundaries are taken from the data. The second is the diagnosis: \autoref{sec:diagnostic} shows how to find the criterion that keeps a country in its class and how much the country has to improve on it.

\subsection{ELECTRE TRI}\label{sec:electre}
ELECTRE TRI was introduced by \citet{yu1992electretri} and is not a contribution of this paper. This section summarises the method as described by \citet{Mousseau1998}, with the notation adapted to our problem. The term \emph{deficit}, defined below, and the way \autoref{eq:class} is written are ours.

Let $a$ be an alternative, here a country, evaluated on the criteria $g_1,\dots,g_n$, all to be maximised, with weights $w_j$ that sum to one. There are $k$ classes, $C_1,\dots,C_k$, ordered from worst to best. The boundary profile $\pf{h}$ separates $C_h$ from $C_{h+1}$, and $g_j(\pf{h})$ is its value on criterion $g_j$. An alternative can be above or below a boundary on each criterion. When it is below, a performance gap separates it from the boundary. We call this gap the \emph{deficit}. The deficit of $a$ on $g_j$ is given by \autoref{eq:deficit}:
\begin{equation}\label{eq:deficit}
\Delta_j=g_j(\pf{h})-g_j(a).
\end{equation}
A positive deficit is the number of points that $a$ needs to reach the boundary. When $a$ is at or above the boundary, $\Delta_j$ is zero or negative, and there is no gap to close.

Three thresholds are used, with $q_j\le p_j<v_j$. They may differ from one boundary to another; the index $h$ is omitted here. A deficit up to $q_j$ is small enough to be ignored, so $q_j$ is called the \emph{indifference threshold}. From $p_j$ on, the deficit is clear and the criterion gives no support to $a$; $p_j$ is the \emph{preference threshold}. From $v_j$ on, the deficit is so large that the criterion alone prevents $a$ from passing the boundary, whatever its other results; $v_j$ is therefore called the \emph{veto threshold}. The partial concordance $c_j$ falls linearly from 1 to 0 as the deficit goes from $q_j$ to $p_j$, and the partial discordance $d_j$ rises linearly from 0 to 1 as it goes from $p_j$ to $v_j$, as described in \autoref{eq:cd}:
\begin{equation}\label{eq:cd}
c_j=\begin{cases}1 & \text{if }\Delta_j\le q_j,\\[2pt] \dfrac{p_j-\Delta_j}{p_j-q_j} & \text{if }q_j<\Delta_j<p_j,\\[6pt] 0 & \text{otherwise,}\end{cases}
\qquad
d_j=\begin{cases}0 & \text{if }\Delta_j\le p_j,\\[2pt] \dfrac{\Delta_j-p_j}{v_j-p_j} & \text{if }p_j<\Delta_j<v_j,\\[6pt] 1 & \text{if }\Delta_j\ge v_j.\end{cases}
\end{equation}
Without a veto, $d_j=0$. To know how far the criteria support the statement ``$a$ is at least as good as $\pf{h}$'', the weights are added, each multiplied by the partial concordance of its criterion. The result, given by \autoref{eq:C}, is the share of the weight that supports the statement, and is called the \emph{global concordance index}:
\begin{equation}\label{eq:C}
C(a,\pf{h})=\sum_{j=1}^{n}w_jc_j.
\end{equation}
It lies between 0 and 1, because the weights sum to one and each $c_j$ is between 0 and 1. As it measures support for $a$, we also call it the weight in favour of $a$. This support is reduced by each criterion whose discordance is greater than the global concordance. The value that remains, given by \autoref{eq:sigma}, is the \emph{credibility} of the statement:
\begin{equation}\label{eq:sigma}
\sigma(a,\pf{h})=C(a,\pf{h})\prod_{j:\,d_j>C(a,\pf{h})}\frac{1-d_j}{1-C(a,\pf{h})}.
\end{equation}
The credibility has to be high enough for the statement to be accepted. The lowest value required, on the same scale from 0 to 1, is the \emph{cutting level} $\lambda$. The statement is accepted when $\sigma(a,\pf{h})\ge\lambda$.

The class is found by comparing the alternative with the boundaries, from the highest, $\pf{k-1}$, to the lowest, $\pf{1}$. The alternative goes to the class just above the first boundary for which the statement is accepted. \citet{Mousseau1998} state this rule in words, as a sequence of comparisons. We write it as a formula, which does not appear in their description but gives the same class. The first boundary accepted on the way down is the highest one accepted. Since the class above $\pf{h}$ is $C_{h+1}$, the number of the class, $\kappa(a)$, is the number of this boundary plus one, as described in \autoref{eq:class}:
\begin{equation}\label{eq:class}
\kappa(a)=\begin{cases}1 & \text{if }\sigma(a,\pf{h})<\lambda\text{ for every }h,\\[2pt] 1+\max\{h:\ \sigma(a,\pf{h})\ge\lambda\} & \text{otherwise.}\end{cases}
\end{equation}
The first case is that of an alternative that passes no boundary and stays in the worst class, $C_1$. In their sequence, this case is covered by an additional boundary, $\pf{0}$, which every alternative passes \citep{mousseau1999electretri}. For example, with five classes there are four boundaries. If the statement is accepted for $\pf{1}$ and $\pf{2}$, but not for $\pf{3}$ and $\pf{4}$, the highest boundary accepted is $\pf{2}$, so $\kappa(a)=1+2=3$ and the alternative is in $C_3$. If it is accepted for all four, $\kappa(a)=5$, the best class.

ELECTRE TRI offers two assignment procedures. The purpose here is to improve environmental performance, so a country should not enter a class when one of its results is far below the lower boundary of that class. We therefore use only the procedure described above, which is the more demanding of the two. It is known in the literature as the pessimistic procedure.

\subsection{Boundaries from quantiles}\label{sec:profiles}
On each criterion, the $k-1$ boundaries divide the countries into $k$ bands, numbered from $h=1$, with the lowest scores, to $h=k$, with the highest. The analyst states the share $\rho_h$ of the countries wanted in each band. We calculate these shares with \autoref{eq:rho}:
\begin{equation}\label{eq:rho}
\rho_h=\frac{r^{\,|h-c|}}{\sum_{i=1}^{k}r^{\,|i-c|}},\qquad h=1,\dots,k,\quad 0<r\le 1,
\end{equation}
where $c$ is the number of the band with the largest share. The exponent $|h-c|$ is the number of steps between band $h$ and band $c$, and each step multiplies the share by $r$. The denominator makes the shares sum to one. The value of $c$ gives the shape. When $k$ is odd, the band in the middle is $c=(k+1)/2$. The shares are then largest in the middle and fall towards both ends, so the shape is called a \emph{diamond}. With $k=5$, for example, $c=3$; with $r=\tfrac12$ the numerators are $\tfrac14$, $\tfrac12$, 1, $\tfrac12$ and $\tfrac14$, their sum is 2.5, and the shares are 10, 20, 40, 20 and 10\%. With $c=1$ the largest share is at the bottom and the shares fall towards the top, so the shape is called a \emph{pyramid}. With $r=1$ the shares are equal for any $c$. Boundaries obtained from these shares are quantiles of the scores, and we call ELECTRE TRI with such boundaries \emph{ELECTRE TRI-Q}.

Let $m_j$ be the number of countries with a score on criterion $g_j$, and $x_{(1)}\le\dots\le x_{(m_j)}$ these scores in increasing order. The number of countries that should be below $\pf{h}$, and the boundary, are given by \autoref{eq:boundary}:
\begin{equation}\label{eq:boundary}
\ell_{jh}=\Bigl\lceil m_j\sum_{i=1}^{h}\rho_i\Bigr\rceil,\qquad g_j(\pf{h})=\tfrac12\bigl(x_{(\ell_{jh})}+x_{(\ell_{jh}+1)}\bigr).
\end{equation}
The sum adds the shares of the bands below $\pf{h}$, written as fractions of one, and $\lceil\cdot\rceil$ rounds up to the next whole number. With shares of 0.10, 0.20, 0.40, 0.20 and 0.10 and 100 countries, $\ell_{j1}=100\times0.10=10$ and $\ell_{j2}=100\times(0.10+0.20)=30$; in the same way, $\ell_{j3}=70$ and $\ell_{j4}=90$. The boundary is the midpoint between two consecutive scores. For example, on climate change mitigation, which has 177 scores, $177\times0.10=17.7$, so $\pf{1}$ should have 18 countries below it. The values in positions 18 and 19 are 15.57 and 16.21, so the boundary is 15.89. Every boundary can be checked in this way against two observed values.

The choice of $r$ has a plain reading. With $r=\tfrac12$ the analyst treats a country as typical unless its result is clearly above or below most others: 40\% of the countries are in the middle band and 10\% in each extreme band. With $r=1$ the analyst has no reason to expect more countries in one band than in another. The shares refer to each criterion. The sizes of the final classes are different, because they depend on all the criteria together.

Two properties follow directly from \autoref{eq:boundary}. First, $\ell_{jh}$ countries are at or below each boundary, so the boundary keeps the stated share of countries below it, apart from rounding and ties. Second, the boundary depends only on two consecutive scores in the ordered list. The first and the last scores of the list are never used here, so making an extreme score more extreme does not move any boundary.

\subsection{The binding criterion and the improvement needed}\label{sec:diagnostic}
This section presents the diagnostic proposed in this paper. It uses the credibility index of ELECTRE TRI without changing it.

Let $a$ be in class $C_h$, with $h<k$. As $k$ is the number of classes, this means that $a$ is not in the best class and there is still a class above it. The boundary between the two classes is $\pf{h}$. The alternative did not pass it, so $\sigma(a,\pf{h})<\lambda$. Only the criteria whose discordance $d_j$ is greater than the global concordance $C(a,\pf{h})$ enter the product of \autoref{eq:sigma} and reduce the credibility. We therefore say that these criteria \emph{block} $a$ at this boundary. The set of blocking criteria is defined in \autoref{eq:block}:
\begin{equation}\label{eq:block}
\mathcal{B}(a)=\{j:\ d_j>C(a,\pf{h})\}.
\end{equation}
This set tells which criteria block $a$, and not only how many. If forests and fisheries block a country, for example, $\mathcal{B}(a)=\{\text{forests},\text{fisheries}\}$. If no criterion blocks it, the set is empty.

Blocking is the effect of the veto. A criterion that reaches its veto threshold has $d_j=1$ and always blocks. A criterion can also block before it reaches this threshold, when $d_j$ is below 1 but greater than $C(a,\pf{h})$. We therefore use the word \emph{blocking}, which covers both situations.

Two obstacles can keep $a$ from passing the boundary. The first is too little weight in favour, $C(a,\pf{h})<\lambda$. As the credibility is never greater than the concordance, $a$ cannot pass in this case, even without a veto. The second is the veto effect of one or more blocking criteria. The two obstacles can occur separately or together, which gives the three cases of \autoref{tab:cases}.

\begin{table}[htbp]\centering\small
\caption{The three reasons why an alternative does not pass a boundary, and what it has to do.}\label{tab:cases}
\begin{tabular}{@{}cll>{\raggedright\arraybackslash}p{5.2cm}@{}}
\toprule
Case & Too little weight in favour? & Blocking criterion? & What the alternative has to do\\
\midrule
1 & Yes, $C(a,\pf{h})<\lambda$ & No & Improve its score on one or more criteria\\
2 & Yes, $C(a,\pf{h})<\lambda$ & Yes, one or more & Improve its score on one or more criteria, and remove the block\\
3 & No, $C(a,\pf{h})\ge\lambda$ & Yes, one or more & Remove the block only\\
\bottomrule
\end{tabular}
\end{table}

If in case 3 a single criterion blocks, it is the only obstacle to the next class. We therefore call it the \emph{binding criterion} of $a$ and write it $j^*(a)$. The two conditions are stated in \autoref{eq:binding}:
\begin{equation}\label{eq:binding}
C(a,\pf{h})\ge\lambda\quad\text{and}\quad \mathcal{B}(a)=\{j^*(a)\}.
\end{equation}

The improvement that $a$ needs on the binding criterion $g_j$ follows directly. With one blocking criterion, \autoref{eq:sigma} becomes \autoref{eq:single}:
\begin{equation}\label{eq:single}
\sigma(a,\pf{h})=C(a,\pf{h})\,\frac{1-d_j}{1-C(a,\pf{h})}.
\end{equation}
Therefore, $\sigma(a,\pf{h})\ge\lambda$ when $d_j\le 1-\lambda\,[1-C(a,\pf{h})]/C(a,\pf{h})$. Since $d_j=(\Delta_j-p_j)/(v_j-p_j)$ between $p_j$ and $v_j$, the largest deficit accepted is given by \autoref{eq:gain}:
\begin{equation}\label{eq:gain}
\Delta_j^{*}=p_j+(v_j-p_j)\Bigl(1-\lambda\,\frac{1-C(a,\pf{h})}{C(a,\pf{h})}\Bigr).
\end{equation}
The improvement needed is the difference between the two deficits, as in \autoref{eq:delta}:
\begin{equation}\label{eq:delta}
\delta_j=\Delta_j-\Delta_j^{*}.
\end{equation} While $g_j(a)$ rises to this point, the deficit is still at least $p_j$, so $c_j=0$ and $C(a,\pf{h})$ does not change. The formula is therefore exact for fixed boundaries.

\emph{Example.} The United Kingdom is in $C_3$ in the main model of \autoref{sec:main}. It scores 10.40 on forests, and the boundary of $C_4$ is 23.86, so the deficit is 13.46. This is slightly more than the veto threshold at this boundary, 13.44, and forests blocks the United Kingdom although the criterion has only 4.5\% of the weight. The other criteria give $C(a,\pf{3})=0.932$. With $p=6.72$ and $\lambda=0.75$, \autoref{eq:gain} gives a largest accepted deficit of 13.07. The United Kingdom needs 0.4 point more on forests, and not the whole 13.46, to reach the next class.

\section{Data and design}\label{sec:design}
This section describes how the method was applied to the 2026 Environmental Performance Index (EPI) \citep{wendling2026epi}. We present the data and the treatment of the missing scores (\autoref{sec:data}) and the choices made for the main model (\autoref{sec:main}).

\subsection{The 2026 Environmental Performance Index}\label{sec:data}
The EPI is a report on the state of the environment in the countries of the world, published every two years by the Yale Center for Environmental Law \& Policy. It shows how close each country is to established environmental targets \citep{wendling2026epi}. We chose it for three reasons. It evaluates many countries with the same method. Its scores, weights and methods are public, so our calculations can be repeated. And it gives separate scores for very different environmental problems, which is necessary to find the specific weakness of a country. The data have limits, and the authors of the index themselves ask for caution with some of them, such as those on waste and on methane emissions in Turkmenistan. We use the scores as published and do not assess their quality.

The 2026 edition evaluates 177 countries on 47 indicators, grouped into 12 issue categories and three policy objectives: ecosystem vitality, environmental health and climate change. On each category a country receives a score from 0 to 100, and higher is better. We take the issue categories as our criteria and keep the weights of the index (\autoref{tab:criteria}). The EPI also gives scores to the indicators and to the whole index. In this paper, ``score'' means the issue category score, unless we say composite score (\autoref{sec:composite}).

\begin{table}[htbp]\centering\small
\caption{Criteria and weights (2026 EPI). The weights are those of the index.}\label{tab:criteria}
\begin{tabular}{@{}llr@{}}
\toprule
Criterion & Objective & Weight (\%)\\
\midrule
Biodiversity and habitat & Ecosystem vitality & 24.75\\
Forests & Ecosystem vitality & 4.50\\
Grasslands & Ecosystem vitality & 4.50\\
Fisheries & Ecosystem vitality & 2.25\\
Air pollution & Ecosystem vitality & 4.50\\
Agriculture & Ecosystem vitality & 2.25\\
Water resources & Ecosystem vitality & 2.25\\
Air quality & Environmental health & 15.00\\
Sanitation and drinking water & Environmental health & 5.00\\
Heavy metals & Environmental health & 3.75\\
Waste management & Environmental health & 1.25\\
Climate change mitigation & Climate change & 30.00\\
\bottomrule
\end{tabular}
\end{table}

Three criteria do not apply to every country. The EPI gives no score on fisheries to 44 countries that are landlocked or have a very small coastline, none on forests to 16 countries with very little tree cover, and none on grasslands to 22 countries with almost no grassland. In total, 82 of the $177\times12=2{,}124$ scores are missing, or 3.9\%, in 72 countries. The other nine criteria have a score for every country. \autoref{tab:missing} lists the 72 countries and marks the criteria on which each one has no score. In 62 of them one criterion has no score, which is 8.3\% of the criteria, and in ten there are two, or 16.7\%. The weight of the missing criteria is small: 2.25 to 9\% of the total. More than half of the 72 countries, 38, have no score on fisheries only.

\begin{table}[htbp]\centering\footnotesize
\caption{The 72 countries without a score on at least one criterion. $\times$: no score. FOR: forests; GRS: grasslands; FSH: fisheries; \%: percentage of the 12 criteria without a score.}\label{tab:missing}
\setlength{\tabcolsep}{4pt}
\begin{tabular}{@{}lcccr@{\hspace{8mm}}lcccr@{}}
\toprule
Country & FOR & GRS & FSH & \% & Country & FOR & GRS & FSH & \%\\
\midrule
Afghanistan &  &  & $\times$ & 8.3 & Malawi &  &  & $\times$ & 8.3\\
Armenia &  &  & $\times$ & 8.3 & Maldives &  & $\times$ &  & 8.3\\
Austria &  &  & $\times$ & 8.3 & Mali &  &  & $\times$ & 8.3\\
Azerbaijan &  &  & $\times$ & 8.3 & Malta & $\times$ & $\times$ &  & 16.7\\
Bahrain & $\times$ &  &  & 8.3 & Mauritania & $\times$ &  &  & 8.3\\
Belarus &  & $\times$ & $\times$ & 16.7 & Mauritius &  & $\times$ &  & 8.3\\
Belgium &  & $\times$ &  & 8.3 & Moldova &  & $\times$ & $\times$ & 16.7\\
Bhutan &  &  & $\times$ & 8.3 & Mongolia &  &  & $\times$ & 8.3\\
Bolivia &  &  & $\times$ & 8.3 & Nepal &  &  & $\times$ & 8.3\\
Bosnia and Herzegovina &  &  & $\times$ & 8.3 & Niger & $\times$ &  & $\times$ & 16.7\\
Botswana &  &  & $\times$ & 8.3 & North Macedonia &  &  & $\times$ & 8.3\\
Brunei Darussalam &  & $\times$ &  & 8.3 & Oman & $\times$ &  &  & 8.3\\
Burkina Faso & $\times$ &  & $\times$ & 16.7 & Palau &  & $\times$ &  & 8.3\\
Burundi &  &  & $\times$ & 8.3 & Paraguay &  &  & $\times$ & 8.3\\
Cabo Verde & $\times$ &  &  & 8.3 & Qatar & $\times$ &  &  & 8.3\\
Central African Rep. &  &  & $\times$ & 8.3 & Rwanda &  &  & $\times$ & 8.3\\
Chad &  &  & $\times$ & 8.3 & Saint Kitts and Nevis &  & $\times$ &  & 8.3\\
Czechia &  &  & $\times$ & 8.3 & Saint Lucia &  & $\times$ &  & 8.3\\
Dem. Rep.\ Congo &  &  & $\times$ & 8.3 & Samoa & $\times$ & $\times$ &  & 16.7\\
Djibouti & $\times$ &  &  & 8.3 & São Tomé and Príncipe &  & $\times$ &  & 8.3\\
Dominica &  & $\times$ &  & 8.3 & Saudi Arabia & $\times$ &  &  & 8.3\\
Eswatini &  &  & $\times$ & 8.3 & Serbia &  &  & $\times$ & 8.3\\
Ethiopia &  &  & $\times$ & 8.3 & Slovakia &  &  & $\times$ & 8.3\\
Grenada &  & $\times$ &  & 8.3 & Slovenia &  &  & $\times$ & 8.3\\
Hungary &  & $\times$ & $\times$ & 16.7 & Solomon Islands &  & $\times$ &  & 8.3\\
Iceland & $\times$ &  &  & 8.3 & St.\ Vincent and the Gren. &  & $\times$ &  & 8.3\\
Iraq &  &  & $\times$ & 8.3 & Switzerland &  &  & $\times$ & 8.3\\
Jordan &  &  & $\times$ & 8.3 & Tajikistan &  &  & $\times$ & 8.3\\
Kazakhstan &  &  & $\times$ & 8.3 & Tonga & $\times$ & $\times$ &  & 16.7\\
Kiribati & $\times$ & $\times$ &  & 16.7 & Trinidad and Tobago &  & $\times$ &  & 8.3\\
Kuwait & $\times$ &  &  & 8.3 & Turkmenistan &  &  & $\times$ & 8.3\\
Kyrgyzstan &  &  & $\times$ & 8.3 & Uganda &  &  & $\times$ & 8.3\\
Laos &  &  & $\times$ & 8.3 & United Arab Emirates & $\times$ &  &  & 8.3\\
Latvia &  & $\times$ &  & 8.3 & Uzbekistan &  &  & $\times$ & 8.3\\
Lesotho &  &  & $\times$ & 8.3 & Zambia &  &  & $\times$ & 8.3\\
Luxembourg &  & $\times$ & $\times$ & 16.7 & Zimbabwe &  &  & $\times$ & 8.3\\
\bottomrule
\end{tabular}
\end{table}

These scores are missing because the criterion does not apply to the country, and not because the data were lost. We therefore do not fill these gaps, and a missing score is not treated as zero. A criterion without a score is removed from the analysis of that country, and the weights of its remaining criteria are divided by their sum, so that they again add up to 1. If $J(a)$ is the set of criteria on which country $a$ has a score, its weights are given by \autoref{eq:what}:
\begin{equation}\label{eq:what}
\hat w_j(a)=\frac{w_j}{\sum_{i\in J(a)}w_i},\qquad j\in J(a).
\end{equation}
They take the place of $w_j$ in \autoref{eq:C}. For Austria, which has no score on fisheries, the other eleven weights add up to 0.9775. After the division they add up to 1, and the weight of biodiversity and habitat, for example, goes from 24.75\% to 25.32\%. This is done for the 72 countries with one or two missing scores. The other 105 countries keep the original weights. The boundaries of a criterion use only the countries that have a score on it.

\subsection{Main model}\label{sec:main}
The main model has $k=5$ classes and boundaries with $r=\tfrac12$. With these values, \autoref{eq:rho} gives the shares and \autoref{eq:boundary} gives the four boundaries of each criterion, which are in \autoref{tab:bounds}. On waste management the highest boundary is 100, the top of the scale, because 25 countries have this score.

\begin{table}[htbp]\centering\small
\caption{Boundaries of the main model, in points of the EPI scale (0 to 100), with $k=5$ and $r=\tfrac12$.}\label{tab:bounds}
\begin{tabular}{@{}lrrrr@{}}
\toprule
Criterion & $\pf{1}$ & $\pf{2}$ & $\pf{3}$ & $\pf{4}$\\
\midrule
Biodiversity and habitat & 17.3 & 33.5 & 52.9 & 62.9\\
Forests & 4.6 & 10.4 & 23.9 & 49.2\\
Grasslands & 21.8 & 44.1 & 72.3 & 87.8\\
Fisheries & 35.8 & 43.9 & 69.5 & 83.5\\
Air pollution & 17.6 & 40.2 & 67.3 & 93.6\\
Agriculture & 30.4 & 43.3 & 60.4 & 70.1\\
Water resources & 2.7 & 17.8 & 63.2 & 95.8\\
Air quality & 18.4 & 26.7 & 50.3 & 78.8\\
Sanitation and drinking water & 20.9 & 34.7 & 68.9 & 91.4\\
Heavy metals & 23.9 & 37.6 & 60.5 & 88.2\\
Waste management & 4.0 & 34.2 & 93.0 & 100.0\\
Climate change mitigation & 15.9 & 29.7 & 46.2 & 63.3\\
\bottomrule
\end{tabular}
\end{table}

No decision maker sets the thresholds. \citet{Rogers1998}, who study environmental criteria in ELECTRE~III, object to arbitrary thresholds whose effect is only examined afterwards by a sensitivity analysis. We therefore take the thresholds from the boundaries themselves. The distance between two consecutive boundaries on criterion $g_j$ is the width of the class between them. For the class just below $\pf{h}$ it is given by \autoref{eq:width}:
\begin{equation}\label{eq:width}
L_{jh}=g_j(\pf{h})-g_j(\pf{h-1}),\qquad g_j(\pf{0})=0,
\end{equation}
where 0 is the lower end of the EPI scale. When a country is compared with $\pf{h}$, the thresholds are given by \autoref{eq:thresholds}:
\begin{equation}\label{eq:thresholds}
q_{jh}=\tfrac14L_{jh},\qquad p_{jh}=\tfrac12L_{jh},\qquad v_{jh}=L_{jh}\ \ (h\ge 2).
\end{equation}
No veto is used at the first boundary, $h=1$.
On forests, for example, $\pf{2}=10.42$ and $\pf{3}=23.86$. For entry into $C_4$ the width is 13.44, so $q=3.36$, $p=6.72$ and $v=13.44$.

The thresholds thus depend on the position on the scale. The same difference does not have the same meaning everywhere: 100 dollars is little between two products that cost about 10{,}000 dollars, and much between two that cost about 110. For this reason, thresholds in the ELECTRE methods may vary with the value on the criterion. \citet{Rogers1998} describe the linear form proposed by \citet{Roy1986}. Here they vary with the boundary, and what defines a large difference is the width of the class at that point of the scale, not the value itself. On forests, where many countries have low scores, $p$ is 2.9 points for entry into $C_3$ and 12.6 for entry into $C_5$. The reasons for each fraction are the following.
\begin{itemize}[nosep]
\item \emph{Preference threshold.} \citet{Costa2007} linked $p$ and $q$ in ELECTRE TRI to the data and to the interval $I$ of the scale: both were equal to the coefficient of variation of the judgements, but never larger than $I/2$. We keep this upper limit, half an interval, and take the class as the interval. We do not use the coefficient of variation. In that study it measured how far consumers disagreed about the same shop; here it would measure differences between countries.
\item \emph{Indifference threshold.} For \citet{Rogers1998}, $q$ marks a difference that begins to be noticed and $p$ a clear preference. In their example, on road traffic noise, $q$ is 2 to 3~dB(A) and $p$ is 5 to 6~dB(A), about twice as much. We keep this proportion, $q=p/2$.
\item \emph{Veto threshold.} \citet{Rogers1998} place $v$ at the point where a result is unacceptable whatever the results on the other criteria. We need such a point for each class. With $v=L$, the veto is complete when the score of the country falls to $\pf{h-1}$. Below this point the country is two classes below the class that it is trying to enter. For entry into $C_2$ no class lies two steps below, and no veto is used.
\item \emph{Cutting level.} We use $\lambda=0.75$, the value of \citet{Costa2007}. The criteria in favour must have three quarters of the weight.
\end{itemize}
These studies support the reasoning, not the exact fractions. Rogers and Bruen ask for thresholds based on how people perceive each impact, and we do not have this information for the EPI scores. The fractions in \autoref{eq:thresholds} are a convention, the same for all criteria, and \autoref{sec:stability} varies them. The cutting level has a consequence that should be known: climate change mitigation has 30\% of the weight, so no country can pass a boundary without at least partial support from this criterion.

The calculations were made in Python, with the NumPy and pandas libraries. Readers who do not write code can sort alternatives with boundaries defined by quantiles in \emph{Visual TriQ} (\url{https://visualtriq.streamlit.app/}), a web application developed by the authors. It gives the boundaries and the classes, but not the binding criterion or the improvement needed.

\section{Results of the application}\label{sec:results}
This section gives the results of the main model of \autoref{sec:main}. We present the class of each country (\autoref{sec:classes}), what keeps it out of the next class and how much improvement is needed (\autoref{sec:binding}), and a check that this improvement changes the class (\autoref{sec:enough}). The stability of these results is studied in \autoref{sec:stability}, and the comparison with other approaches comes in \autoref{sec:comparison}.

\subsection{Classes of the countries}\label{sec:classes}
\begin{figure}[htbp]\centering
\includegraphics[width=\linewidth]{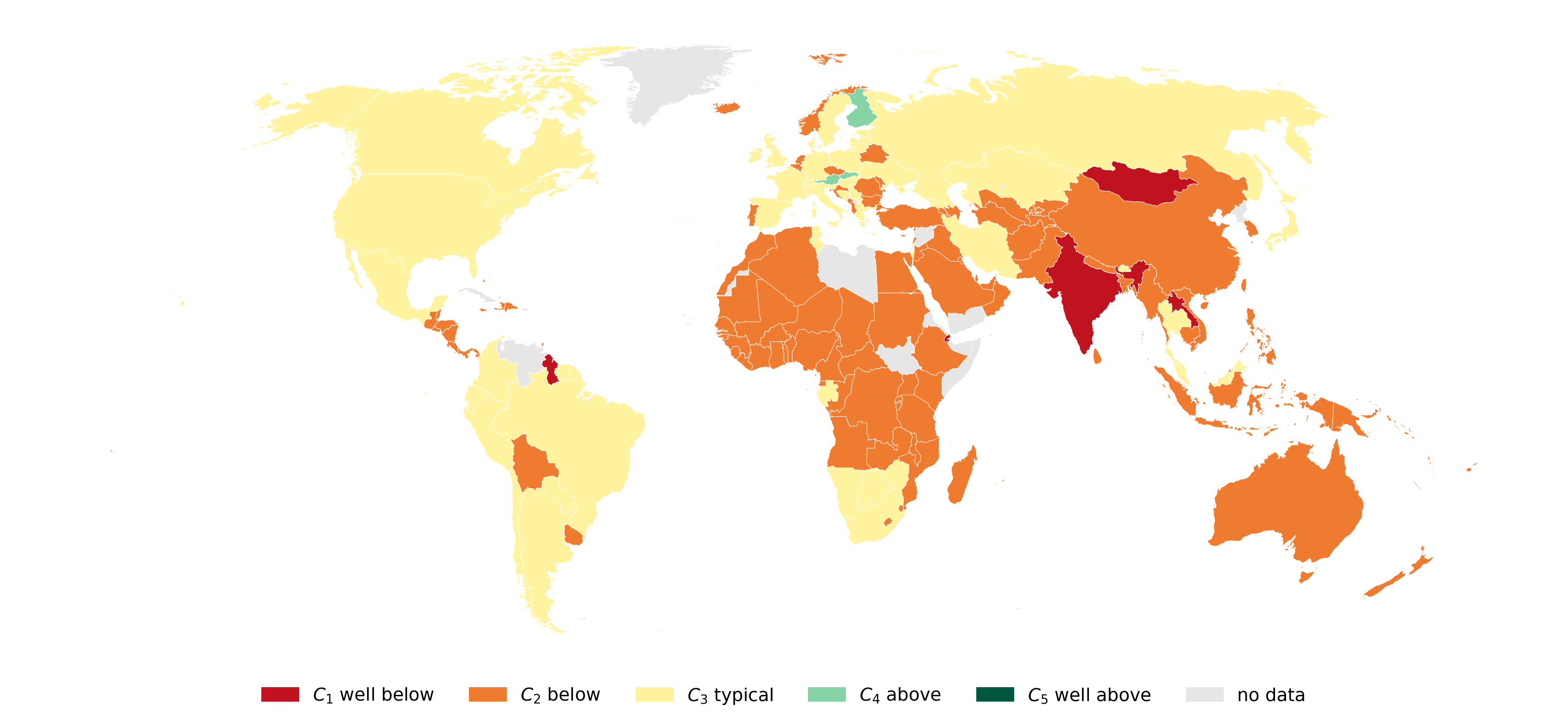}
\caption{Class of each country in the main model, from $C_1$ (worst, red) to $C_5$ (best, dark green). No country is in $C_5$. Grey: not in the EPI.}\label{fig:map}
\end{figure}

\autoref{fig:map} shows the class of each country, obtained by applying the proposed model to the EPI data. There are 6, 115, 53, 3 and 0 countries in the classes from $C_1$ to $C_5$. The three countries in $C_4$ are Austria, Finland and Slovakia. The veto has a large effect on this result: without it, 69 of the 177 countries would be in a higher class, and seven countries would be in $C_5$.

\subsection{What keeps each country out of the next class, and the improvement needed}\label{sec:binding}
No country is in $C_5$, so all 177 have a next class to reach. \autoref{tab:causes} gives the reasons why they did not reach it, with the cases of \autoref{tab:cases}. In 46 countries a single criterion is the only obstacle.

\begin{table}[htbp]\centering\small
\caption{Why each country is not in the next class (main model).}\label{tab:causes}
\begin{tabular}{@{}lr@{}}
\toprule
Reason & Countries\\
\midrule
Not enough weight in favour, no blocking criterion (case 1) & 10\\
Not enough weight in favour and at least one blocking criterion (case 2) & 98\\
Enough weight in favour, two or more blocking criteria (case 3) & 23\\
Enough weight in favour, \textbf{one} blocking criterion (case 3, binding criterion) & \textbf{46}\\
\bottomrule
\end{tabular}
\end{table}

\autoref{tab:binding} lists these 46 countries, with the binding criterion of each one and the improvement needed on it. The United Kingdom, for example, is in $C_3$. It scores 10.4 on forests, the boundary of $C_4$ is 23.9, and 0.4 point more on this criterion is enough to move up. Two results follow from the table.

\begin{table}[htbp]\centering\footnotesize
\caption{The 46 countries that a single criterion keeps out of the next class, by criterion. Boundary: lower boundary of the next class on the criterion. Need: improvement needed to move up to the next class, in points.}\label{tab:binding}
\begin{tabular}{@{}llcrrr@{}}
\toprule
Binding criterion & Country & Class & Score & Boundary & Need\\
\midrule
Forests & Honduras & $C_2$ & 4.8 & 10.4 & 0.1\\
 & United Kingdom & $C_3$ & 10.4 & 23.9 & 0.4\\
 & Bolivia & $C_2$ & 3.8 & 10.4 & 0.9\\
 & Hungary & $C_3$ & 10.2 & 23.9 & 0.9\\
 & Algeria & $C_2$ & 3.5 & 10.4 & 1.3\\
 & Sweden & $C_3$ & 8.7 & 23.9 & 2.3\\
 & Australia & $C_2$ & 2.2 & 10.4 & 2.5\\
 & Poland & $C_3$ & 8.3 & 23.9 & 2.7\\
 & Czechia & $C_2$ & 1.9 & 10.4 & 2.9\\
 & Greece & $C_3$ & 7.8 & 23.9 & 3.2\\
 & Estonia & $C_3$ & 6.9 & 23.9 & 4.1\\
\addlinespace[2pt]
Agriculture & Norway & $C_2$ & 28.8 & 43.3 & 1.8\\
 & Slovenia & $C_3$ & 39.8 & 60.4 & 4.3\\
 & Japan & $C_3$ & 39.2 & 60.4 & 5.7\\
 & United Arab Emirates & $C_2$ & 23.2 & 43.3 & 7.3\\
 & Saudi Arabia & $C_2$ & 23.3 & 43.3 & 7.9\\
 & Cyprus & $C_2$ & 20.3 & 43.3 & 10.3\\
 & Montenegro & $C_2$ & 17.9 & 43.3 & 12.7\\
 & Malta & $C_2$ & 17.0 & 43.3 & 13.7\\
 & Trinidad and Tobago & $C_2$ & 12.2 & 43.3 & 18.4\\
\addlinespace[2pt]
Fisheries & New Zealand & $C_2$ & 35.5 & 43.9 & 0.4\\
 & Romania & $C_2$ & 35.0 & 43.9 & 0.9\\
 & France & $C_3$ & 44.1 & 69.5 & 1.1\\
 & Italy & $C_3$ & 43.3 & 69.5 & 2.1\\
 & Albania & $C_2$ & 32.5 & 43.9 & 3.5\\
 & Bulgaria & $C_2$ & 28.8 & 43.9 & 7.1\\
 & Netherlands & $C_2$ & 28.3 & 43.9 & 7.7\\
 & Belgium & $C_2$ & 16.8 & 43.9 & 19.3\\
\addlinespace[2pt]
Grasslands & Costa Rica & $C_2$ & 22.2 & 44.1 & 0.3\\
 & Croatia & $C_2$ & 21.8 & 44.1 & 0.4\\
 & Equatorial Guinea & $C_2$ & 21.8 & 44.1 & 0.4\\
 & Denmark & $C_3$ & 40.6 & 72.3 & 4.9\\
 & South Korea & $C_2$ & 13.1 & 44.1 & 9.6\\
\addlinespace[2pt]
Heavy metals & Moldova & $C_2$ & 22.7 & 37.6 & 1.4\\
 & Azerbaijan & $C_2$ & 19.6 & 37.6 & 4.5\\
 & Belarus & $C_2$ & 10.7 & 37.6 & 13.5\\
 & Egypt & $C_2$ & 0.0 & 37.6 & 24.5\\
\addlinespace[2pt]
Biodiversity and habitat & Fiji & $C_2$ & 13.5 & 33.5 & 5.8\\
 & Türkiye & $C_2$ & 9.1 & 33.5 & 10.2\\
\addlinespace[2pt]
Air pollution & São Tomé and Príncipe & $C_2$ & 14.0 & 40.2 & 4.4\\
 & Seychelles & $C_2$ & 10.2 & 40.2 & 7.9\\
\addlinespace[2pt]
Water resources & Uganda & $C_2$ & 3.9 & 17.8 & 0.2\\
 & Sri Lanka & $C_2$ & 1.1 & 17.8 & 2.5\\
\addlinespace[2pt]
Sanitation and drinking water & Kenya & $C_2$ & 22.3 & 34.7 & 0.2\\
 & Benin & $C_2$ & 19.3 & 34.7 & 3.1\\
\addlinespace[2pt]
Waste management & Bahamas & $C_2$ & 0.0 & 34.2 & 4.3\\
\bottomrule
\end{tabular}
\end{table}

First, the binding criterion differs between groups of countries. It is forests in 11 countries, agriculture in 9 and fisheries in 8; grasslands in 5; heavy metals in 4; biodiversity and habitat, air pollution, water resources, and sanitation and drinking water in 2 each; and waste management in one. Climate change mitigation is never a binding criterion, and the model itself explains this. A criterion that blocks gives no support, and without the 30\% of climate change the weight in favour is at most 70\%, below $\lambda=0.75$. It is a blocking criterion in 28 countries, always with too little weight in favour.

Second, the improvement needed varies widely: from 0.1 to 24.5 points, with a median of 3.3. It is at most 1 point for 11 of the 46 countries and at most 5 points for 30, but more than 10 points for eight. Countries in the same class, with the same type of obstacle, can therefore be at very different distances from the next class. Honduras needs 0.1 point on forests, while Egypt, which scores 0 on heavy metals, needs 24.5. The improvement is smaller than the deficit because the model has a tolerance. In most cases it takes the country out of the band that is two classes below the one it is trying to enter. The discordance grows gradually, so a country can also be blocked just above that band, as France is on fisheries.

\subsection{Checking the improvement needed}\label{sec:enough}
\autoref{sec:binding} gave the improvement that each of the 46 countries needs. This section checks whether a country that improves by this value really moves up, first with fixed boundaries and then with boundaries computed again from the new data.

With the boundaries fixed, we made two checks. When each of the 46 countries raises its score on the binding criterion by exactly this value, all of them move up to the next class. When the increase is only 0.001 point smaller, none of them moves up. The value calculated is therefore the smallest improvement that changes the class.

Boundaries taken from the data can also move with the country that improves. We therefore repeated the test, now computing the boundaries and the thresholds again after the change. The same improvement is then enough for only three countries. For the others we increased it in steps of 0.01 point until the country moved up. More is needed because these countries leave the band that held them back and push its upper boundary up a little, which also changes the thresholds. The effect is small: the extra improvement that makes all 46 move up has a median of 0.2 point and a maximum of 1.3, and at most one other country changes class. When the improvement is used as a target, a margin of about one and a half points covers this effect.

These results hold when one country improves and the others stay the same. If many countries improve together, the boundaries rise with them.

\section{Stability of the results}\label{sec:stability}
The main model contains values that we chose, the cutting level and the thresholds, and weights that were chosen by the authors of the EPI. This section asks whether the results of \autoref{sec:results} stay the same when these values change. The rule for the boundaries does not change here: they are always the quantiles with $r=\tfrac12$. We first change the parameters (\autoref{sec:oneatatime}) and then the weights (\autoref{sec:weights}). The last part uses the most demanding values of the parameters, to show all that a country lacks to enter the next class (\autoref{sec:full}).

\subsection{The parameters of the model}\label{sec:oneatatime}
The main model uses $\lambda=0.75$, $q=L/4$, $p=L/2$ and $v=L$, where $L$ is the class width. According to \autoref{eq:width}, a value $L_{jh}$ is computed for each criterion $g_j$ and each boundary $\pf{h}$, so the thresholds also change with the criterion and the boundary. We changed the cutting level $\lambda$, the pair $(q,p)$ and the veto threshold $v$, one at a time, and kept the other values. As in \autoref{eq:thresholds}, no veto is used at the first boundary. For each new value we sorted the 177 countries again and counted:
\begin{enumerate}[nosep]
\item the countries that stay in the class of the main model, and those that go to a higher or to a lower class;
\item the countries that have a binding criterion;
\item among the 46 countries of \autoref{tab:binding}, those in which the binding criterion of the main model still blocks the next class, alone or with other obstacles, and those in which it is still the only obstacle.
\end{enumerate}

\begin{table}[htbp]\centering\small\setlength{\tabcolsep}{5pt}
\caption{Effect of changing one parameter of the main model. The first four columns give the values used in each line, and the value that differs from the main model is in bold. $L$: width of the class just below the boundary. The last two columns refer to the 46 countries of \autoref{tab:binding}: number in which the binding criterion of the main model still blocks the next class, and in which it is still the only obstacle.}\label{tab:oneatatime}
\begin{tabular}{@{}cccc@{\hspace{1.4em}}rrr@{\hspace{1.4em}}r@{\hspace{1.4em}}rr@{}}
\toprule
\multicolumn{4}{@{}c@{\hspace{1.4em}}}{Parameters} & \multicolumn{3}{c@{\hspace{1.4em}}}{Class of the 177 countries} & Countries with a & \multicolumn{2}{c@{}}{The 46 countries}\\\cmidrule(r{1.2em}){1-4}\cmidrule(r{1.2em}){5-7}\cmidrule{9-10}
$\lambda$ & $q$ & $p$ & $v$ & same (\%) & higher & lower & binding criterion & blocks & only\\
\midrule
\multicolumn{10}{@{}l}{\emph{Main model}}\\
0.75 & $L/4$ & $L/2$ & $L$ & 100 & 0 & 0 & 46 & 46 & 46\\
\addlinespace[3pt]
\multicolumn{10}{@{}l}{\emph{Other cutting levels} ($q=L/4$, $p=L/2$, $v=L$)}\\
\textbf{0.50} & $L/4$ & $L/2$ & $L$ & 93 & 12 & 0 & 57 & 46 & 43\\
\textbf{0.55} & $L/4$ & $L/2$ & $L$ & 94 & 11 & 0 & 57 & 46 & 44\\
\textbf{0.60} & $L/4$ & $L/2$ & $L$ & 95 & 9 & 0 & 57 & 46 & 44\\
\textbf{0.65} & $L/4$ & $L/2$ & $L$ & 97 & 6 & 0 & 57 & 46 & 46\\
\textbf{0.70} & $L/4$ & $L/2$ & $L$ & 97 & 5 & 0 & 55 & 46 & 46\\
\textbf{0.80} & $L/4$ & $L/2$ & $L$ & 97 & 0 & 5 & 41 & 45 & 41\\
\textbf{0.85} & $L/4$ & $L/2$ & $L$ & 93 & 0 & 12 & 40 & 45 & 40\\
\textbf{0.90} & $L/4$ & $L/2$ & $L$ & 87 & 0 & 23 & 28 & 45 & 28\\
\textbf{0.95} & $L/4$ & $L/2$ & $L$ & 73 & 0 & 48 & 19 & 45 & 18\\
\textbf{1.00} & $L/4$ & $L/2$ & $L$ & 33 & 0 & 118 & 0 & 26 & 0\\
\addlinespace[3pt]
\multicolumn{10}{@{}l}{\emph{Other ratios between $q$ and $p$: $q=p/3$ and $q=p$} ($\lambda=0.75$, $p=L/2$, $v=L$)}\\
0.75 & $\mathbf{L/6}$ & $L/2$ & $L$ & 98 & 0 & 3 & 44 & 46 & 43\\
0.75 & $\mathbf{L/2}$ & $L/2$ & $L$ & 97 & 6 & 0 & 47 & 46 & 44\\
\addlinespace[3pt]
\multicolumn{10}{@{}l}{\emph{Other sizes of $q$ and $p$, with $q=p/2$} ($\lambda=0.75$, $v=L$)}\\
0.75 & $\mathbf{L/8}$ & $\mathbf{L/4}$ & $L$ & 86 & 0 & 24 & 37 & 46 & 36\\
0.75 & $\mathbf{3L/8}$ & $\mathbf{3L/4}$ & $L$ & 93 & 12 & 0 & 46 & 46 & 42\\
\addlinespace[3pt]
\multicolumn{10}{@{}l}{\emph{No tolerance: $q=p=0$} ($\lambda=0.75$, $v=L$)}\\
0.75 & \textbf{0} & \textbf{0} & $L$ & 77 & 0 & 40 & 34 & 46 & 30\\
\addlinespace[3pt]
\multicolumn{10}{@{}l}{\emph{Other veto thresholds} ($\lambda=0.75$, $q=L/4$, $p=L/2$)}\\
0.75 & $L/4$ & $L/2$ & $\mathbf{0.75L}$ & 89 & 0 & 20 & 55 & 46 & 36\\
0.75 & $L/4$ & $L/2$ & $\mathbf{1.5L}$ & 73 & 48 & 0 & 22 & 46 & 16\\
0.75 & $L/4$ & $L/2$ & $\mathbf{2L}$ & 66 & 61 & 0 & 12 & 43 & 7\\
0.75 & $L/4$ & $L/2$ & \textbf{none} & 61 & 69 & 0 & 0 & 0 & 0\\
\bottomrule
\end{tabular}
\end{table}

\autoref{tab:oneatatime} shows the results. The cutting level $\lambda$ goes from 0.50 to 1.00, in steps of 0.05. The classes change little over most of this range: with $\lambda$ between 0.50 and 0.85, at least 93\% of the countries keep their class. The changes grow above 0.85, because more and more countries do not have enough weight in favour. At 0.95, 48 countries go down. At 1.00 a country needs the full support of every criterion, and 118 countries go down. No country has a binding criterion at this level, since any criterion without full support already makes the weight insufficient.

The effect on the diagnosis is not symmetric. When $\lambda$ is lower than in the main model, the binding criterion is still the only obstacle in at least 43 of the 46 countries. When $\lambda$ is higher, it still blocks 45 of them up to 0.95, but the lack of weight becomes a second obstacle in more and more cases.

For $q$ and $p$ we separated two questions. The first is the ratio between them. In the main model $q=p/2$, so the distance over which the alternative is still indifferent to the boundary, $q$, is equal to the distance from there to a clear preference, $p-q$. An analyst may think that the second distance should be larger. This is the case in \citet{Lootsma1997}, who places the indifference threshold of ELECTRE~III at one step of a common scale of grades and the preference threshold at three steps. We take only this proportion, $q=p/3$, in which the second distance is twice the first. With $q=p$ it is zero: preference begins where indifference ends. The ratio has little effect: with the same $p$, at least 97\% of the countries keep their class, and the binding criterion is still the only obstacle in 43 and 44 of the 46 countries. The second question is the size of the two thresholds, with the same ratio. It matters more. When both are cut by half, 24 countries go down; when both are 50\% larger, 12 countries go up.

We also removed the two thresholds, with $q=p=0$. There is then no tolerance: a criterion on which the country is just below the boundary gives no support at all. In this case 77\% of the countries keep their class and 40 go down. The binding criterion still blocks all the 46 countries, but it is the only obstacle in 30. In the other 16 the weight in favour is no longer enough. The thresholds therefore matter for the diagnosis, and mainly because they decide whether small deficits count as a lack of support.

The veto threshold has a larger effect than moderate changes in $\lambda$. When $v$ is larger, fewer deficits are large enough to block. With $v=2L$, 61 countries go to a higher class and only 12 have a binding criterion. Without a veto there is none. The weakness itself does not disappear: with $v=2L$, the criterion of the main model still blocks 43 of the 46 countries. What changes is whether it is the \emph{only} obstacle. The other 39 countries have already gone up to a higher class, and other obstacles appear at the next boundary, most often too little weight in favour.

The changes above were made one at a time. We also combined the values of \autoref{tab:oneatatime}. We left out $\lambda=1$ and the model without a veto, because no country can then have a binding criterion, and the combinations in which $p$ is not smaller than $v$. This gives 230 versions of the model. On average, the binding criterion of the main model still blocks the next class in 92\% of them and is the only obstacle in 48\%. The weakness is therefore found under most choices, but the statement that it is the \emph{only} obstacle depends on them. It also depends on the country. In Trinidad and Tobago the criterion is the only obstacle in all the versions, and in Montenegro in all but one. These countries are far from the boundary. The United Kingdom needs only 0.4 point, and forests is its only obstacle in 23\% of the versions. The percentages for each country are available on request.

\subsection{Weights}\label{sec:weights}
The weights used in the main model are those defined by the team of the 2026 EPI. To see whether the diagnosis depends on them, we replaced them by many other sets of weights, drawn at random around the EPI weights, and sorted the countries again with each set. This is a Monte Carlo simulation in which all the weights change at the same time \citep{Butler1997}.

The same principle is used in stochastic multicriteria acceptability analysis (SMAA) and in its version for ELECTRE TRI, SMAA-TRI \citep{Tervonen2009}. \citet{Matos2024}, for example, used SMAA with PROMETHEE to rank 180 countries, also with weights drawn from a Dirichlet distribution. What differs here is the result that we count. SMAA-TRI gives the share of the draws in which an alternative is assigned to each class. We calculate the share in which the criterion named by the main model still blocks the country, and the share in which it is the only obstacle.

The values drawn have to be positive and sum to one, as the weights do, and their mean has to be equal to the EPI weights. The Dirichlet distribution has these properties and has been used before to model the weights of criteria \citep{Mohammadi2020}. We therefore drew the sets from it. The steps are the following:
\begin{enumerate}[nosep]
\item Draw a set of 12 weights, as in \autoref{eq:dir}:
\begin{equation}\label{eq:dir}
(w'_1,\dots,w'_{12})\sim\text{Dirichlet}(\gamma w_1,\dots,\gamma w_{12}),\qquad \gamma=50,
\end{equation}
where $w_j$ is the EPI weight of criterion $g_j$. The larger the number $\gamma$, the closer the sets are to the EPI weights; it is called the \emph{concentration}.
\item For each country that has no score on one or more criteria, adjust the weights of the remaining criteria by using \autoref{eq:what}.
\item Sort the 177 countries with these weights. The boundaries, the thresholds and $\lambda=0.75$ are those of the main model.
\item For each of the 46 countries, take the boundary just above its class with these weights, and check whether the binding criterion of the main model blocks it there, alone or with other obstacles, and whether it is the only obstacle.
\item Repeat steps 1 to 4 for $N=2{,}000$ sets of weights, and calculate for each country the percentage of sets in which the criterion blocks and in which it is the only obstacle, as in \autoref{eq:blocks} and \autoref{eq:only}:
\begin{align}
\text{blocks}(a)&=\frac{100}{N}\,\Bigl|\bigl\{s:\ j^*(a)\in\mathcal{B}^{(s)}(a)\bigr\}\Bigr|,\label{eq:blocks}\\
\text{only}(a)&=\frac{100}{N}\,\Bigl|\bigl\{s:\ C^{(s)}(a)\ge\lambda\ \text{and}\ \mathcal{B}^{(s)}(a)=\{j^*(a)\}\bigr\}\Bigr|,\label{eq:only}
\end{align}
where $C^{(s)}(a)$ and $\mathcal{B}^{(s)}(a)$ are the global concordance (the weight in favour) and the set of blocking criteria of country $a$ at that boundary with the set of weights $s$.
\end{enumerate}
The random numbers come from the default generator of NumPy, with seed 20261223. The mean of each weight is the EPI weight, and its standard deviation is given by \autoref{eq:sd}:
\begin{equation}\label{eq:sd}
\text{SD}(w'_j)=\sqrt{\frac{w_j(1-w_j)}{\gamma+1}}.
\end{equation}
For climate change mitigation, with 30\% of the weight in the EPI, this is 6.4 percentage points.

On average over the 46 countries, the criterion blocks in 99\% of the sets of weights and is the only obstacle in 94\%. For 38 of the 46 countries it is the only obstacle in at least 98\% of the sets. The lowest values are those of Kenya (38\%), Fiji and T\"urkiye (55\%), Uganda (62\%) and Benin (67\%). In the main model the weight in favour of these five countries is between 0.752 and 0.801, just above $\lambda=0.75$. A small change in the weights can take it below this level, and the lack of weight in favour then becomes a second obstacle.

We repeated the calculation with $\gamma=20$ and $\gamma=100$, for which the standard deviation of the weight of climate change mitigation is 10.0 and 4.6 percentage points. The result is similar: the criterion blocks in 99\% of the sets in both cases, and is the only obstacle in 91\% and 95\%. The weights therefore matter much less than the veto threshold. This is expected: the discordance on a criterion depends on the deficit of the country and not on the weight of the criterion.

\subsection{The most demanding case: the full target}\label{sec:full}
The previous tests changed the parameters and the weights around the values of the main model. This section takes the parameters to their most demanding values, $\lambda=1$ and $q=p=0$. The purpose is no longer to test the stability of the results, but to answer another question: what is missing for a country to have every criterion at the level of the next class?

With these values there is no tolerance and every criterion has to be in favour. A country is in a class only if it reaches the lower boundary of that class on every criterion. To enter the next class it has to remove every deficit, and we call this the \emph{full target}. The veto has no effect here, because a single deficit is already enough to keep the country out.

To obtain it for each country, we took its class with these values, listed the criteria on which its score is below the next boundary $\pf{h}$, and calculated the deficit on each one, as in \autoref{eq:full}:
\begin{equation}\label{eq:full}
\mathcal{T}(a)=\{j\in J(a):\ \Delta_j>0\},\qquad \Delta_j=g_j(\pf{h})-g_j(a).
\end{equation}
France, for example, is in $C_3$ in this reading and in the main model. The main model asks for 1.1 points on fisheries to enter $C_4$. The full target asks for 25.4 points on fisheries, 14.1 on grasslands and 8.6 on forests. No country is above $C_3$ with the full target. In 72 countries a single criterion is below the next boundary, and the median country has two. The list for each country is available on request. The two readings answer different questions: the main model shows what blocks the next class now, and the full target shows all that is missing to have every criterion at the level of that class.

\section{Comparison with other approaches}\label{sec:comparison}
The results above come from an outranking model with boundaries defined by quantiles. We now compare them with those of other approaches. We first take the boundaries from the data with other rules (\autoref{sec:rules}). We then leave the outranking model: we define the composite score (\autoref{sec:composite}), compare its bands with the classes (\autoref{sec:bands}), look at the countries that are well placed by the composite score but held back by one criterion (\autoref{sec:high}), and check whether a simpler calculation finds the same criterion (\autoref{sec:simple}).

\subsection{The rule for the boundaries}\label{sec:rules}
The main model takes the boundaries from quantiles with $r=\tfrac12$. There are other ways of taking them from the data. We sorted the countries with four other rules, and compared the results with those of the rule adopted in this paper. The other rules are:
\begin{enumerate}[nosep]
\item \emph{Quantiles with $r=1$}: \autoref{eq:rho} and \autoref{eq:boundary} with $r=1$. Each band of a criterion has the same share of countries, 20\%.
\item \emph{Equal intervals}: the range between the smallest and the largest score is divided into five equal parts, as in \autoref{eq:ei}:
\begin{equation}\label{eq:ei}
g_j(\pf{h})=x_{(1)}+\frac{h}{5}\bigl(x_{(m_j)}-x_{(1)}\bigr),\qquad h=1,\dots,4.
\end{equation}
\item \emph{Mean and standard deviation}: with $\mu_j$ the mean and $\tau_j$ the sample standard deviation of the scores, the boundaries are given by \autoref{eq:msd}:
\begin{equation}\label{eq:msd}
g_j(\pf{h})=\mu_j+\bigl(h-\tfrac52\bigr)\tau_j,\qquad h=1,\dots,4.
\end{equation}
They are at $-1.5$, $-0.5$, $0.5$ and $1.5$ standard deviations from the mean. On forests and water resources $\pf{1}$ is negative, and it is taken as 0 to calculate the widths.
\item \emph{Natural breaks}: the ordered scores are divided into five groups of consecutive values, so that the scores within each group are as similar as possible. The last positions of the groups, $0=t_0<t_1<\dots<t_5=m_j$, solve \autoref{eq:nb}:
\begin{equation}\label{eq:nb}
\min_{t_1,\dots,t_4}\ \sum_{h=1}^{5}\ \sum_{i=t_{h-1}+1}^{t_h}\bigl(x_{(i)}-\bar x_h\bigr)^2,\qquad g_j(\pf{h})=\tfrac12\bigl(x_{(t_h)}+x_{(t_h+1)}\bigr),
\end{equation}
where $\bar x_h$ is the mean of group $h$. This grouping problem was studied by \citet{Fisher1958}, who proved that the best groups are always made of consecutive values. It is also the problem of $k$-means clustering in one dimension, and we solved it exactly with the dynamic programming recurrence described by \citet{Wang2011}. As in \autoref{eq:boundary}, each boundary is a midpoint between two scores.
\end{enumerate}
Only the rule changes. The weights, the cutting level and the way of obtaining the thresholds from the width of the classes are those of the main model. For each rule we computed the boundaries of the 12 criteria, sorted the 177 countries again, and recorded the class and the binding criterion, if there is one. The purpose is not to say which rule is the best in general, but to see whether the diagnosis of the countries stays the same.

\autoref{tab:rules} shows the results. The classes depend on the rule: with the other rules, between 66 and 85\% of the countries keep the class of the main model. The list of countries with a binding criterion also depends on it. With mean and standard deviation, 59\% of the 46 countries keep the same binding criterion; with natural breaks, 43\%; with $r=1$, 39\%; and with equal intervals, 33\%. With three of the four other rules, when the diagnosis changes it is rarely because another criterion takes the place of the first one: usually the criterion is no longer alone, or the country has moved to another class. Equal intervals are the exception, with another criterion in 17\% of the countries. This rule depends on the smallest and the largest value, and the scores on forests show the effect: half of the countries are below 17, but the largest value is 100.

\begin{table}[htbp]\centering\small
\caption{Main model with each rule for the boundaries. All the rules use the parameters of the main model: the EPI weights, $\lambda=0.75$, $q=L/4$, $p=L/2$ and $v=L$, with no veto at the first boundary, where $L$ is the width of the class obtained with each rule. The last three columns refer to the 46 countries of \autoref{tab:binding}: percentage with the same binding criterion, with another one, and with none.}\label{tab:rules}
\begin{tabular}{@{}lccccc@{}}
\toprule
 & Countries in & Same class as & \multicolumn{3}{c}{Binding criterion (\%)}\\\cmidrule(l){4-6}
Rule & $C_1/C_2/C_3/C_4/C_5$ & main model (\%) & same & another & none\\
\midrule
Quantiles, $r=\tfrac12$ (main) & 6/115/53/3/0 & 100 & 100 & 0 & 0\\
Mean and standard deviation & 3/96/76/2/0 & 85 & 59 & 0 & 41\\
Natural breaks & 18/140/19/0/0 & 71 & 43 & 4 & 52\\
Quantiles, $r=1$ & 27/128/22/0/0 & 67 & 39 & 0 & 61\\
Equal intervals & 20/143/14/0/0 & 66 & 33 & 17 & 50\\
\bottomrule
\end{tabular}
\end{table}

\subsection{Composite score}\label{sec:composite}
The composite score is a weighted average. The scores and the weights are the same as in the main model, and \autoref{eq:S} gives the average for each country:
\begin{equation}\label{eq:S}
S(a)=\sum_{j\in J(a)}\hat w_j(a)\,g_j(a).
\end{equation}
This score is in practice the EPI itself. For the 105 countries with a score on all 12 criteria, our calculation gives the value published by the EPI. For the 72 countries with missing scores the two values differ by at most 1.5 points, because the weight of a missing criterion is shared in different ways: here among all the other criteria, and in the EPI only among those of the same policy objective. This is why Luxembourg is first here and Estonia second, while in the EPI it is the other way round.

The weights do not have the same meaning in the two methods. In the composite score they are exchange rates between points on different criteria. In ELECTRE TRI they are the votes of each criterion. Using the same numbers in both keeps the comparison simple, but it is a choice. \autoref{sec:weights} showed the effect of other weights.

\subsection{Classes and composite bands}\label{sec:bands}
The EPI publishes a score and a rank for each country, but it does not divide the countries into groups. To compare the composite score with the five classes, we therefore made the groups ourselves. We order the countries by $S(a)$ and cut the list into five bands, from 1 (lowest) to 5 (highest), with 10, 20, 40, 20 and 10\% of the countries. These are the shares used for the boundaries of each criterion ($r=\tfrac12$). The top band has 17 countries, which are also the first 17 in the EPI. In this paper, we call them the \emph{leaders}.

The class and the band are obtained in different ways. In the class, the country is compared with the boundaries on each criterion, and one weak result can keep it out. In the band, good results on some criteria can compensate for weak results on others. A country has the same position in both when the number of its class is equal to the number of its band.

This happens for 63 of the 177 countries. The class is lower than the band for 100 countries and higher for 14. For 66 of these 100, the lower class comes from the veto: without it they would move up. The weighted average grants these countries a position that one weak result would deny them in the outranking model.

\subsection{Countries with a high composite score and a single obstacle}\label{sec:high}
Of the 46 countries of \autoref{tab:binding}, 28 are in the two top bands of the composite score. \autoref{tab:high} compares the band of each one with its class. The difference is large. The class is one level below the band for three countries, two levels below for 22, and three levels below for the Netherlands, Norway and Czechia, which are in band 5 and in class $C_2$. The United Kingdom is third by the composite score, but in $C_3$.

\begin{table}[htbp]\centering\footnotesize
\caption{Countries in the two top bands of the composite score that a single criterion keeps out of the next class. Rank: position by the composite score.}\label{tab:high}
\begin{tabular}{@{}lrccl@{}}
\toprule
Country & Rank & Composite band & Class & Binding criterion\\
\midrule
Estonia & 2 & 5 & $C_3$ & Forests\\
United Kingdom & 3 & 5 & $C_3$ & Forests\\
Netherlands & 5 & 5 & $C_2$ & Fisheries\\
France & 7 & 5 & $C_3$ & Fisheries\\
Norway & 8 & 5 & $C_2$ & Agriculture\\
Sweden & 9 & 5 & $C_3$ & Forests\\
Denmark & 11 & 5 & $C_3$ & Grasslands\\
Greece & 13 & 5 & $C_3$ & Forests\\
Slovenia & 14 & 5 & $C_3$ & Agriculture\\
Japan & 16 & 5 & $C_3$ & Agriculture\\
Czechia & 17 & 5 & $C_2$ & Forests\\
Poland & 21 & 4 & $C_3$ & Forests\\
Italy & 22 & 4 & $C_3$ & Fisheries\\
Belgium & 23 & 4 & $C_2$ & Fisheries\\
Bulgaria & 24 & 4 & $C_2$ & Fisheries\\
Malta & 25 & 4 & $C_2$ & Agriculture\\
Australia & 26 & 4 & $C_2$ & Forests\\
New Zealand & 31 & 4 & $C_2$ & Fisheries\\
Hungary & 33 & 4 & $C_3$ & Forests\\
Romania & 34 & 4 & $C_2$ & Fisheries\\
Cyprus & 35 & 4 & $C_2$ & Agriculture\\
Croatia & 36 & 4 & $C_2$ & Grasslands\\
South Korea & 37 & 4 & $C_2$ & Grasslands\\
Seychelles & 42 & 4 & $C_2$ & Air pollution\\
United Arab Emirates & 43 & 4 & $C_2$ & Agriculture\\
Costa Rica & 44 & 4 & $C_2$ & Grasslands\\
Albania & 45 & 4 & $C_2$ & Fisheries\\
Belarus & 53 & 4 & $C_2$ & Heavy metals\\
\bottomrule
\end{tabular}
\end{table}

\begin{figure}[htbp]\centering
\includegraphics[width=.92\linewidth]{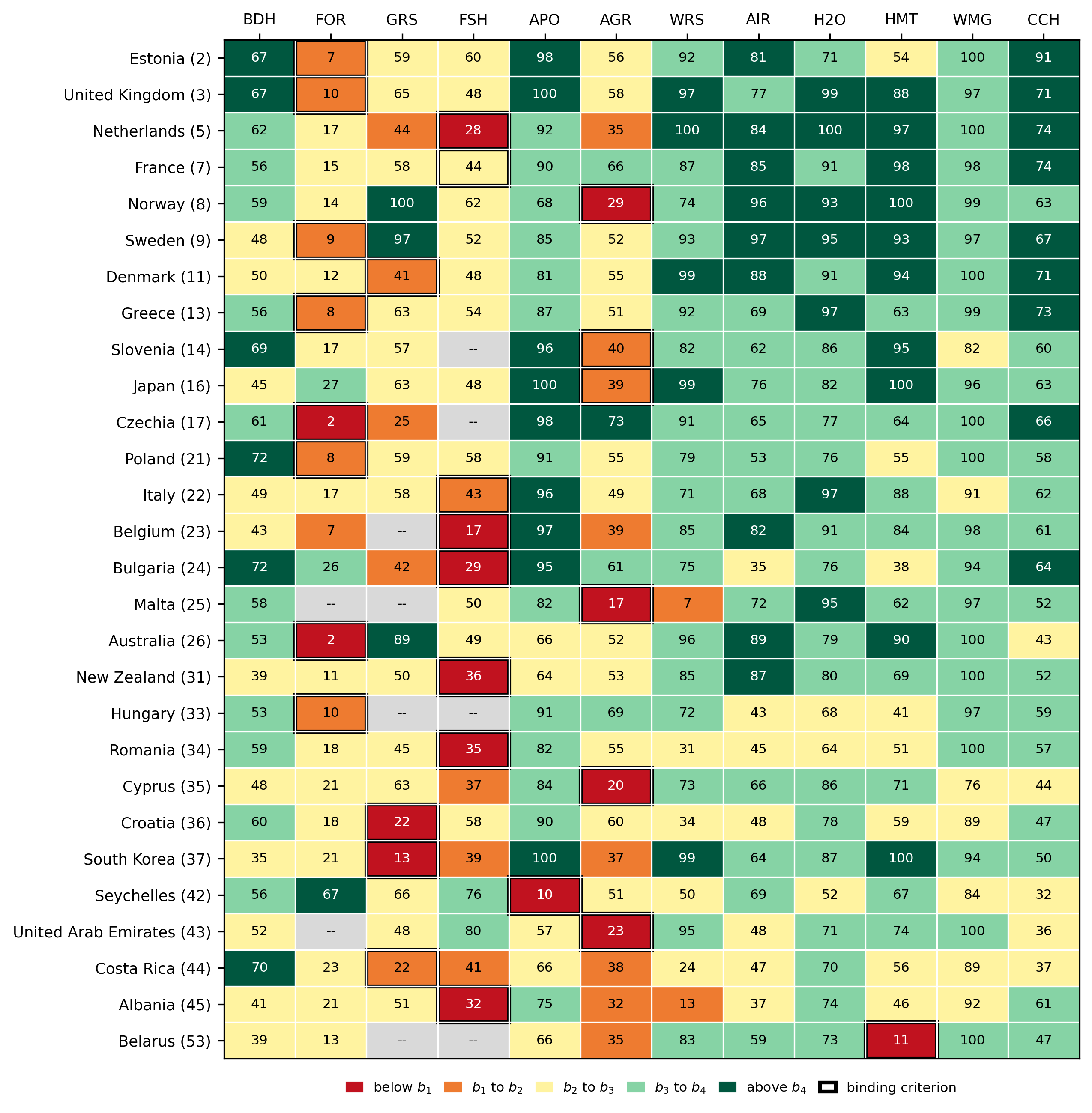}
\caption{The countries of \autoref{tab:high} on the twelve criteria. In brackets: position by the composite score. Outlined cell: binding criterion. Grey: no value. BDH: biodiversity and habitat; FOR: forests; GRS: grasslands; FSH: fisheries; APO: air pollution; AGR: agriculture; WRS: water resources; AIR: air quality; H2O: sanitation and drinking water; HMT: heavy metals; WMG: waste management; CCH: climate change mitigation.}\label{fig:heat}
\end{figure}

\autoref{fig:heat} shows the same 28 countries on all the criteria, and explains why their average is high. Each row is a country, and the colours go from red, for the lowest band of a criterion, to dark green, for the highest. In 21 of the 28 rows, at least half of the scores are in the two green bands. In 17 rows, the binding criterion is the only red or orange cell. All 16 red cells of the figure are binding criteria. The columns show where the weaknesses are. On biodiversity and habitat, air quality and climate change mitigation, which together have about 70\% of the weight, none of these countries is in the two lowest bands. The binding criteria are forests, fisheries, agriculture, grasslands, air pollution and heavy metals, and none of them has more than 4.5\% of the weight. The figure also separates two situations. In Estonia and the United Kingdom, the binding criterion is the only one in the two lowest bands. The Netherlands, Belgium, South Korea, Costa Rica and Albania have two other criteria there, so other weak results remain after the binding criterion improves.

The leaders are not uniformly strong. Each of the 17 leaders has at least one blocking criterion. In eleven of them it is the only obstacle: forests for Estonia, the United Kingdom, Sweden, Greece and Czechia; agriculture for Norway, Slovenia and Japan; fisheries for the Netherlands and France; and grasslands for Denmark. In four others, Luxembourg, Germany, Austria and Spain, the weight in favour is enough, but two or more criteria block. In the last two, Finland and Switzerland, the weight is not enough either. Small weights hide these weaknesses in the average. Belgium, for example, scores 16.8 on fisheries. Raising it to the median country (54.1) would add only 0.9 point to its composite score.

\subsection{Simpler calculations}\label{sec:simple}
A reader may ask whether the weakness named by the binding criterion could be found without the outranking model. We therefore use four simple calculations. Each one names, for each country, the criterion that looks weakest.

Only the criteria on which the country has a score, the set $J(a)$, are used, with the weights of \autoref{eq:what}. The criterion named by calculation $t$ is $j_t(a)$, with $t=1,\dots,4$:
\begin{enumerate}[nosep]
\item \emph{Lowest score}: the criterion with the smallest score of the country, as in \autoref{eq:s1}:
\begin{equation}\label{eq:s1}
j_1(a)=\arg\min_{j\in J(a)}\,g_j(a).
\end{equation}
\item \emph{Lowest relative position}: the criterion on which the country has the lowest rank, as a share of the countries with a score on it, as in \autoref{eq:s2}:
\begin{equation}\label{eq:s2}
j_2(a)=\arg\min_{j\in J(a)}\,R_j(a),\qquad R_j(a)=\frac{1}{m_j}\left(B_j(a)+\frac{E_j(a)+1}{2}\right),
\end{equation}
where $m_j$ is the number of countries with a score on $g_j$, as in \autoref{eq:boundary}, $B_j(a)$ is the number of countries with a score below $g_j(a)$, and $E_j(a)$ is the number with a score equal to $g_j(a)$, including $a$. Countries with equal scores thus receive their average rank.
\item \emph{Largest weighted shortfall to 100}: the criterion on which the country loses most points in the composite score, as in \autoref{eq:s3}:
\begin{equation}\label{eq:s3}
j_3(a)=\arg\max_{j\in J(a)}\,\hat w_j(a)\,\bigl(100-g_j(a)\bigr).
\end{equation}
\item \emph{Largest weighted shortfall to the median country}: the same calculation, with the median score $M_j$ of the countries on $g_j$ in the place of 100, as in \autoref{eq:s4}:
\begin{equation}\label{eq:s4}
j_4(a)=\arg\max_{j\in J(a)}\,\hat w_j(a)\,\bigl(M_j-g_j(a)\bigr).
\end{equation}
\end{enumerate}
In the United Kingdom, for example, the binding criterion is forests. The country scores 10.4 on it, its lowest score. It is in position 49 of 161 countries, counted from the lowest, so $R_j=0.30$, its lowest relative position. The weighted shortfall to the median, $0.045\times(16.8-10.4)=0.3$, is also its largest. Calculations 1, 2 and 4 therefore name forests. Calculation 3 names climate change mitigation: the country scores 71.0 on it, one of the best results in the world, but the loss in the composite score is $0.30\times(100-71.0)=8.7$ points. On forests it is only $0.045\times(100-10.4)=4.0$ points.

We made the four calculations for each of the 46 countries with a binding criterion. Let $A^*$ be the set of these countries and $j^*(a)$ the binding criterion of $a$ in the main model, \autoref{eq:binding}. For each calculation we counted the countries in which the two criteria are the same, as in \autoref{eq:count}:
\begin{equation}\label{eq:count}
N_t=\bigl|\{a\in A^*:\ j_t(a)=j^*(a)\}\bigr|,\qquad t=1,\dots,4.
\end{equation}
\autoref{tab:simple} gives $N_t$ for the 46 countries and for the eleven leaders among them. The lowest score, for example, names the binding criterion in 28 of the 46 countries, or 61\%, but in only five of the eleven leaders. It names forests for all eleven, because the scores on forests are low in most countries: the median is 16.8. The weighted shortfall to 100 is the natural way to read a weakness in a composite score, but it agrees in only 4\% of the countries and in none of the leaders. It always points to climate change mitigation or to biodiversity and habitat, the two criteria with the largest weights. The weighted shortfall to the median country agrees in half of the countries.

\begin{table}[htbp]\centering\small
\caption{Number of countries in which each simple calculation names the binding criterion of the main model.}\label{tab:simple}
\begin{tabular}{@{}lrr@{}}
\toprule
Calculation: the criterion on which the country has & 46 countries & 11 leaders\\
\midrule
1. its lowest score & 28 (61\%) & 5\\
2. its lowest relative position & 46 (100\%) & 11\\
3. its largest weighted shortfall to 100 & 2 (4\%) & 0\\
4. its largest weighted shortfall to the median country & 23 (50\%) & 9\\
\bottomrule
\end{tabular}
\end{table}

Only the lowest relative position names the same criterion in all 46 countries. This is a consequence of the model: a binding criterion is one on which the country is about two classes below the class that it is trying to enter, while no other criterion is as far below, and the classes come from positions among the countries. A very simple calculation is therefore enough to find \emph{which} criterion to look at. It does not do the rest. We also applied calculation 2 to all the 177 countries. For every country there is a criterion on which its relative position is lowest, but in only 46 of the 177 is that criterion the only obstacle to the next class. In 121 others it blocks, but there are other obstacles, and in 10 it does not block. The outranking model separates these cases and gives the improvement that is enough.

\section{Discussion}\label{sec:discussion}
We now discuss what the results mean for those who use the index. We consider what the outranking model adds to a composite score, how to use the diagnosis of a country, whether the shares chosen for the boundaries are close to the data, and the limits of the study.

\subsection{What the outranking model adds}
That a compensatory model and a non-compensatory one give different results is well known. The results above allow a more precise answer to the question of what a planner gains with the outranking model. It adds three things. It separates the 46 countries held back by one weakness from those with several obstacles (\autoref{tab:causes}). It states the improvement that is enough, which is smaller than the distance to the boundary (\autoref{tab:binding}). And it shows on which choices the conclusion depends (\autoref{sec:stability}).

There are also things that it does not add. It is not needed to find the criterion on which a country is weakest, because the relative position on each criterion does this as well (\autoref{tab:simple}). And it does not remove value judgements. It moves them to the veto threshold, where they can be seen. Whether a result two classes below on fisheries, a criterion with 2.25\% of the weight, should keep a country out of a better class is a decision about values. In the average the answer is hidden in the weights. In ELECTRE TRI it has to be given, and without a veto there is no binding criterion.

\subsection{How to use the diagnosis}\label{sec:use}
We suggest reading the result for each country in this order:
\begin{enumerate}[nosep]
\item look at the reason in \autoref{tab:causes}; if there is not enough weight in favour, removing a block is not enough, and the country has to improve on criteria that add this weight;
\item if there is a binding criterion, check whether it remains an obstacle, and the only one, when the parameters change (\autoref{sec:oneatatime});
\item when it remains the only obstacle in most versions of the model, as for Montenegro and Belgium, the weakness deserves priority in the discussion;
\item when it blocks in most versions but is seldom the only obstacle, as for Albania and Denmark, treat it as one weakness among others;
\item discuss the veto threshold of that criterion with the people responsible before using the improvement as a target.
\end{enumerate}
For Belgium, for example, the reading is as follows. There is enough weight in favour and a single blocking criterion, fisheries. An improvement of 19.3 points on it is enough to enter $C_3$. The criterion remains the only obstacle in 90\% of the versions of the model. Fisheries should therefore come first in the discussion of priorities.

The improvement needed is a reference for setting priorities. It is not a forecast, and it says nothing about cost. When the cost of each action is known, the inverse sorting problem \citep{Mousseau2018,Ozpeynirci2021} is the appropriate tool.

The improvement needed is also only a first step. After it, the country is in a better class but still below the boundary on that criterion, and the other criteria may be below it too. Someone concerned with the environment may not accept a target that leaves a quarter of the weight without support. The full target of \autoref{sec:full} can then be used beside the improvement needed: the first shows the whole way, and the second shows where to begin.

\subsection{Does the diamond represent the data?}
The main model uses the diamond, the shares given by $r=\tfrac12$. A diamond states that most countries are close to the middle and few are at the extremes. This can be compared with the data, and we did it in three steps:
\begin{enumerate}[nosep]
\item We divided the scale of each criterion into five intervals of 20 points (0 to 20, 20 to 40, and so on) and calculated the percentage of the countries in each one. A score equal to a limit goes to the upper interval.
\item We compared these percentages with four shapes, from the lowest to the highest interval: the diamond (10, 20, 40, 20 and 10\%); equal shares (20\% in each); the pyramid, \autoref{eq:rho} with $r=\tfrac12$ and $c=1$ (52, 26, 13, 6 and 3\%); and the inverted pyramid (the same values in the opposite order).
\item For each shape we added the absolute differences between the five pairs of percentages, as in \autoref{eq:shape}:
\begin{equation}\label{eq:shape}
D=\sum_{i=1}^{5}\bigl|f_i-\rho_i\bigr|,
\end{equation}
where $f_i$ is the percentage of countries in interval $i$ and $\rho_i$ the percentage given by the shape. The closest shape is the one with the smallest $D$.
\end{enumerate}
On climate change mitigation, for example, the percentages are 15, 38, 34, 12 and 1\%. The value of $D$ is 46 for the diamond, 66 for equal shares, 79 for the pyramid and 130 for the inverted pyramid, so the diamond is the closest.

The diamond is the closest shape for 6 of the 12 criteria: biodiversity and habitat, fisheries, agriculture, sanitation and drinking water, heavy metals, and climate change mitigation. Together they have 68\% of the weight. Equal shares are the closest for five: grasslands, air pollution, water resources, air quality and waste management, although 41\% of the countries score 80 or more on waste management. On grasslands and on sanitation and drinking water the two shapes are almost equally close. The pyramid is the closest for forests, where 61\% of the countries are in the lowest interval.

The diamond is thus a reasonable description of the criteria with most weight, but not of all. The shares are a choice of the analyst and do not reveal the shape of the data. When another shape is more natural for a criterion, \autoref{eq:rho} can be used with other values of $r$ and $c$, one criterion at a time.

\subsection{Limitations}
The boundaries are relative: they compare countries with one another, and not with an ecological limit. A country can be in a good class and still be far from what is needed. When a scientific or legal limit exists for a criterion, it should be used as the boundary. The fractions of the class width that give the thresholds were set by us and are the same for all criteria; they do not measure errors in the data or how people perceive the differences. Where a class is wide, the thresholds are large: on waste management, for entry into $C_4$, $q=14.7$ and $p=29.4$ points. A real application would set the veto thresholds with those concerned. A country close to a boundary can change its diagnosis with a very small change in its score, as the example of the United Kingdom shows. The tests refer to one index, and the countries were not consulted. A criterion without a score cannot block a country, so the diagnosis of the countries without a score on forests, grasslands or fisheries refers only to their other criteria. The four simple calculations were compared with the model only for the countries for which the model gives a binding criterion. Finally, the values of the parameters tested were chosen by us, so the percentages describe these versions of the model and are not probabilities.

\section{Conclusion}\label{sec:conclusion}
We identified which weaknesses keep each country out of the next environmental performance class, how much the country must improve when a single criterion is the only obstacle, and how far these results depend on the model. For 46 of the 177 countries the only obstacle is a single criterion, and for half of them about 3 points are enough. None of the 17 leaders of the composite score reaches the best class: each has at least one blocking criterion, and in eleven it is the only obstacle. The criterion named is an obstacle under most of the choices tested, whereas the statement that it is the only one is less certain and should be reported country by country.

For pratctice, we recommend publishing three items next to a composite score: the weakness that blocks the next class, if there is only one; the improvement that is enough; and the share of reasonable model choices under which the finding holds. Future work could set the veto thresholds with stakeholders, include the cost of each improvement, and apply the diagnostic to regions and municipalities, where the people who set the policies can take part in the analysis.

\section*{Data  availability}
The 2026 EPI scores and weights used were taken from the files at \url{https://epi.yale.edu/}, downloaded on 5 December 2026. The EPI is published by the Yale Center for Environmental Law \& Policy under a CC BY-NC-SA 4.0 licence. The classes and the diagnosis of each country, and the detailed results of \autoref{sec:enough}, \autoref{sec:stability}, \autoref{sec:rules} and \autoref{sec:simple}, are available from the corresponding author on request. 

\section*{Acknowledgments and funding}
This study was financed in part by the Coordena\c{c}\~ao de Aperfei\c{c}oamento de Pessoal de N\'ivel Superior (CAPES), Finance Code 001; by the Conselho Nacional de Desenvolvimento Cient\'ifico e Tecnol\'ogico (CNPq), Grant No. 314737/2026-0; and by the Funda\c{c}\~ao Carlos Chagas Filho de Amparo \`a Pesquisa do Estado do Rio de Janeiro (FAPERJ), Grant No. E-26 200.408/2026. The funders had no role in the study.

\section*{Author contributions}
\textbf{Helder Gomes Costa:} conceptualization, methodology, data curation, writing -- original draft, writing -- review and editing, funding acquisition. \textbf{Leonardo Fernandes Costa:} software, writing -- review and editing.

\section*{Competing interests}
The authors declare no competing interests.

\section*{Declaration of AI tool use}
The authors used ChatGPT (OpenAI) and Claude (Anthropic) tomprove and edit the  text, to improve the Python and \LaTeX{} code, and to support searching for and checking references.  The AI tools are not listed as authors. The authors are solely responsible for the ideas, concepts, and the entire content of this manuscript, including the methods, results, declarations, and references.

\bibliographystyle{apacite}
\bibliography{referencias}
\end{document}